\documentclass[twocolumn]{aastex701}

\shorttitle{SMC Cepheids Heat Up and Spread Out with Age}
\shortauthors{Murray}

\begin{document}

\title{The SMC is heating up and spreading out with age}

\correspondingauthor{Claire Murray}
\email{cmurray1@stsci.edu}

\author[0000-0002-7743-8129]{Claire E. Murray}
\affil{Space Telescope Science Institute,
3700 San Martin Drive,
Baltimore, MD 21218, USA}
\email{cmurray1@stsci.edu}

\author[0000-0001-5388-0994]{Sten Hasselquist}
\affiliation{Space Telescope Science Institute, 
3700 San Martin Drive, 
Baltimore, MD 21218, USA}
\email{shasselquist@stsci.edu}

\author[0000-0003-1680-1884]{Yumi Choi}
\affiliation{NOIRLab, 950 N. Cherry Ave, Tucson, AZ 85719, USA}
\email{yumi.choi@noirlab.edu}

\author[0000-0003-0588-7360]{Christina W. Lindberg}
\affiliation{Center for Astrophysics $\vert$ Harvard \& Smithsonian, 60 Garden St., Cambridge, MA 02138, USA}
\altaffiliation{JC Ryan Post-Doctoral Fellow}
\email{christina.lindberg@live.com}  

\begin{abstract}

The SMC has been strongly disturbed by its interaction with the LMC, and its three-dimensional structure and kinematics differ depending on whether they are traced by old stars, young stars or gas. Classical Cepheids, whose pulsation period encodes both an age and a distance, provide a single, homogeneous tracer of how this structure has evolved over the past $\sim10\rm s-100s$ of Myr. Using $2456$ fundamental-mode Cepheids from the OGLE-IV SMC catalog, cross-matched to VMC near-infrared photometry and \emph{Gaia} DR3 astrometry, we show that older SMC Cepheids are kinematically hotter, geometrically deeper and more distant than younger ones. Their dispersion in proper motion grows as a power law in age with index $\beta=0.32\pm0.05$. This index is similar to that of the Milky Way disk, but SMC Cepheids of age $\sim200\rm\, Myr$ are as hot as MW disk stars of age $\sim 10\rm\,Gyr$. In addition, their line-of-sight depth grows with age following a power law with index $\gamma=0.17\pm0.06$. If the period-luminosity relation continues linearly below its break at $2.95$ d, Cepheids older than $\sim130$ Myr lie on average $\Delta=2.53\pm0.32$ kpc farther away than younger ones. The kinematic and distance trends rely on different observables and yet point to the same picture: young Cepheids are dynamically cold and spatially concentrated, while older Cepheids are progressively hotter and more extended. The rapid rise in dispersion with age adds to a growing body of evidence that the SMC is being actively reshaped rather than dynamically settled.

\end{abstract}


\section{Introduction}
\label{sec:intro}

The SMC is a key laboratory for understanding the formation and evolution of galaxies. Its proximity at $\sim62$ kpc \citep{degrijs2015} allows individual stars and clouds to be resolved in gas with one-fifth Solar metallicity \citep{russell1992}, making it a benchmark for star formation and interstellar medium physics at low metallicity. Its ongoing interaction with the more massive LMC, including a close passage or direct collision within the last few hundred Myr \citep{besla2012,diazbekki2012,zivick2018,choi2022, besla2026}, also makes it the closest example of a gas-rich dwarf galaxy being actively reshaped by a companion. 

However, leveraging the SMC to resolve key questions in galaxy physics first requires knowing its three-dimensional structure and dynamical state, which remain uncertain. Despite decades of scrutiny, the structure and kinematics of the SMC look different depending on which stars or gas are used to trace them. Old red giants form a roughly spheroidal system with little rotation \citep{harris2006, gaiacollaboration2018, niederhofer2018, niederhofer2021, zivick2018}. Younger stellar populations are significantly extended along the line of sight \citep[$10$s of kpc;][]{mathewson1988, jacyszyn2016,scowcroft2016,ripepi2017}, show little evidence for rotation \citep{murray2019}, and exhibit strong outward streaming motions \citep{zivick2018,oey2018,nakano2025,vijayasree2026}. In addition, the youngest stars and the gas appear to be arranged into distinct structures superimposed along the line-of-sight \citep{murray2024}. 

One way to resolve this complexity and how it arose is to use a tracer that carries its own age, distance, and velocity information, so that structure and kinematics can be tied to a specific epoch and position. Classical Cepheids provide just this. Their pulsation periods follow a tight period-luminosity relation, which yields a distance for each star \citep{leavitt1912, madore1991}. The same period also constrains the star's age, because longer-period Cepheids are more massive and shorter-lived \citep{bono2005}. The SMC hosts thousands of Cepheids with ages ranging from $\sim10$ to a few hundred Myr \citep{soszynski2015}, which spans the expected timeline of the most recent close encounter with the LMC \citep{zivick2018, choi2022, rathore2026, besla2026}. Previous studies have repeatedly demonstrated that Cepheids are excellent tracers of the SMC’s three-dimensional structure, including the line-of-sight depth and variations in the on-sky distribution of young and old populations \citep{subramanian2015, scowcroft2016, jacyszyn2016, ripepi2017, deb2019, ripepi2026}, as well as kinematics \citep{nakano2025}.

\begin{figure*}[ht!]
\centering
\includegraphics[width=\textwidth]{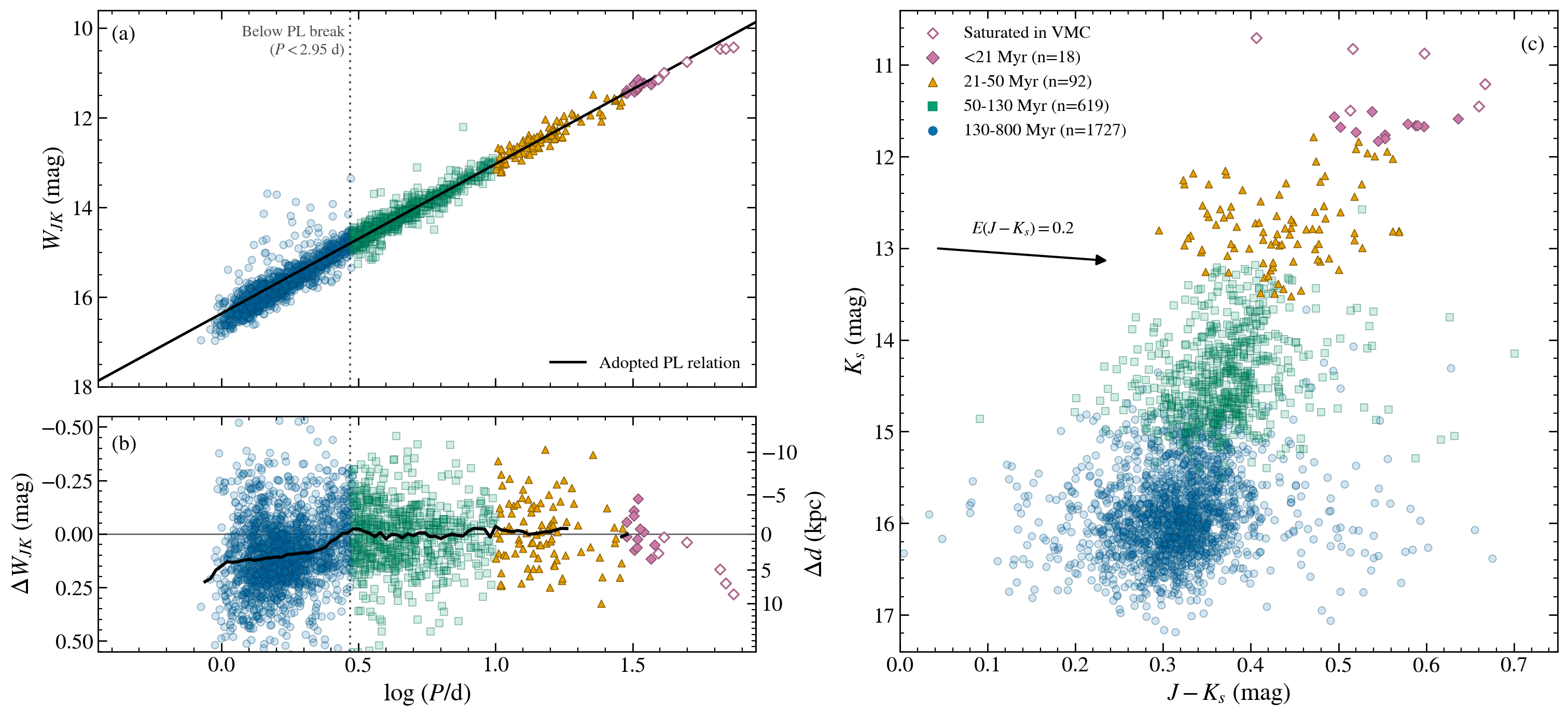}
\caption{(a) The $W_{JK}$ period-luminosity relation. The line shows our adopted slope \citep{ripepi2017}, with its zero-point set by the Cepheids above the PL break (dotted line denotes the break). This zero-point is used for display only. Our distances use the sample mean (Section~\ref{sec:data-pl}). (b) Residuals from this relation, with their running median. The equivalent distance offset at $62\rm\,kpc$ is shown at right. (c) Near-infrared color-magnitude diagram of the SMC F-mode Cepheids, with each age bin (Section~\ref{sec:data-age}) shown by a different color and symbol. The arrow shows the reddening vector for $E(J-K_s)=0.2$ mag, along which the Wesenheit index $W_{JK}$ (Equation~\ref{eq:wjk}) is constant. Open diamonds mark the six Cepheids that are saturated in VMC (Section~\ref{sec:extent}).}
\label{fig:cmd}
\end{figure*}

Age-tagged tracers such as Cepheids can also show how a galaxy's stellar motions change over time. In an isolated disk like the Milky Way, older stars move faster because they have been gradually scattered by spiral arms and molecular clouds, a process known as secular heating \citep{wielen1977,nordstrom2004,aumer2009}. The SMC is different. Its motions are dominated by galaxy-scale stretching driven by the LMC \citep{zivick2018,nakano2025}, and its large line-of-sight depth \citep[e.g.,][]{scowcroft2016} projects these ordered motions into the observed velocity spread. Beneath these ordered motions, the random motions of each population reflect both the turbulence of the gas it formed from and any disturbance it has experienced since \citep{leaman2017}. Measuring how these random motions and the line-of-sight depth change with age can therefore show how strongly the LMC has disturbed the SMC's young stars, and when.

In this Letter, we analyze how the SMC's kinematics and line-of-sight structure have evolved over the past several hundred Myr, using $2456$ fundamental-mode Cepheids with optical and near-infrared photometry from the OGLE and VMC surveys \citep{soszynski2015, ripepi2017} along with proper motions from \emph{Gaia} DR3 \citep{gaiadr3_2023}.

\section{Data and Methods}
\label{sec:data}

\subsection{Sample}
\label{sec:data-ogle}

Our sample consists of the SMC Cepheids in the OGLE-IV catalog of classical Cepheids in the Magellanic System \citep{soszynski2015}, cross-matched by star identifier to the VMC near-infrared catalog of \citet{ripepi2017}. The resulting catalog contains $4793$ sources with VMC $J$ and $K_s$ mean magnitudes, OGLE pulsation periods, mode classifications, and $V$ and $I$ mean magnitudes. We use both OGLE and VMC because the near-infrared magnitudes are less sensitive to dust and to errors in a Cepheid's color and therefore give more precise distances than the optical magnitudes \citep{ripepi2017}.

From this catalog, we selected only the $2684$ Cepheids that pulsate in the fundamental (F) mode, which avoids converting overtone periods to their fundamental-mode equivalents. The longest overtone period in the catalog is $4.5$ days, so this removes only Cepheids older than $\sim70$ Myr (Section~\ref{sec:data-age}). We additionally excluded three ultra-long-period Cepheids from our sample, defined as $P>80$ d, because they follow a flatter period-Wesenheit relation than classical Cepheids \citep{bird2009}. 

To measure their kinematics, we cross-matched the Cepheids to \emph{Gaia} DR3 \citep{gaiamission2016,gaiadr3_2023} within $1\arcsec$ and retained the nearest match per source. This recovers proper motions for $2677$ of the $2681$ Cepheids ($99.9\%$).

Finally, we removed Cepheids that are likely blended with a neighboring star. A blend makes a Cepheid appear brighter, and thus closer, and also corrupts its proper motion. We excluded Cepheids whose \emph{Gaia} astrometric fit has a renormalized unit weight error (RUWE) above $1.4$, a common threshold for unresolved companions \citep{lindegren2021,belokurov2020}, as well as the $4$ Cepheids without a \emph{Gaia} proper motion. This removed $225$ Cepheids ($8\%$), in similar proportions at all ages, and leaves $2456$ sources in our final sample.

\subsection{Distances}
\label{sec:data-pl}

Classical Cepheids obey a tight relation between pulsation period and luminosity (PL), which was first discovered in the SMC itself \citep{leavitt1912}. Once the PL relation is calibrated, a star's period and apparent brightness constrain its distance. To remove the dimming and reddening by dust, we use Wesenheit indices \citep{madore1982}, which combine two passbands so that the reddening terms cancel. We use standard near-infrared and optical indices,

\begin{eqnarray}
W_{JK} &=& K_s - 0.69\,(J-K_s), \label{eq:wjk} \\
W_{VI} &=& I - 1.55\,(V-I),
\end{eqnarray}

\noindent following \citet{ripepi2017} and \citet{soszynski2015}, respectively. Each obeys a period-Wesenheit relation of the form $W = a\log P + b$. For simplicity, we refer to these as PL relations below.

A key complication to this model is that the slope of the PL relation in the SMC changes at a period of $2.95$ days \citep{bauer1999,ripepi2016}. This ``break'', seen clearly in our sample (Figure~\ref{fig:cmd}a,b), could be intrinsic to the Cepheids themselves, for example through a change in the shape of the instability strip at low masses \citep{bauer1999} or a difference in chemical composition \citep{soszynski2010}. Alternatively, it could arise if shorter-period Cepheids lie at a different average distance than longer-period ones, as first suggested by \citet{bauer1999}. The LMC offers one test, because its Cepheids lie at nearly the same distance, and their fundamental-mode $W_{JK}$ relation shows no break \citep{ripepi2022}. Our photometry offers a second test. A difference in distance shifts every passband by the same amount, while differences in temperature or reddening do not. We find that Cepheids below the break are consistently fainter than the PL relation fitted above it by a median of $0.09$-$0.11$ mag in each of the $V$, $I$, $J$ and $K_s$ bands. As a result, their colors match the period-color relations fitted above the break to within $0.015$ mag, as expected if a difference in distance causes the break. The break is particularly critical for our analysis because the oldest Cepheids in our sample have the shortest periods, and nearly all lie below the break. We discuss this further in Section~\ref{sec:offset}.

\begin{figure*}[t]
\centering
\includegraphics[width=0.85\textwidth]{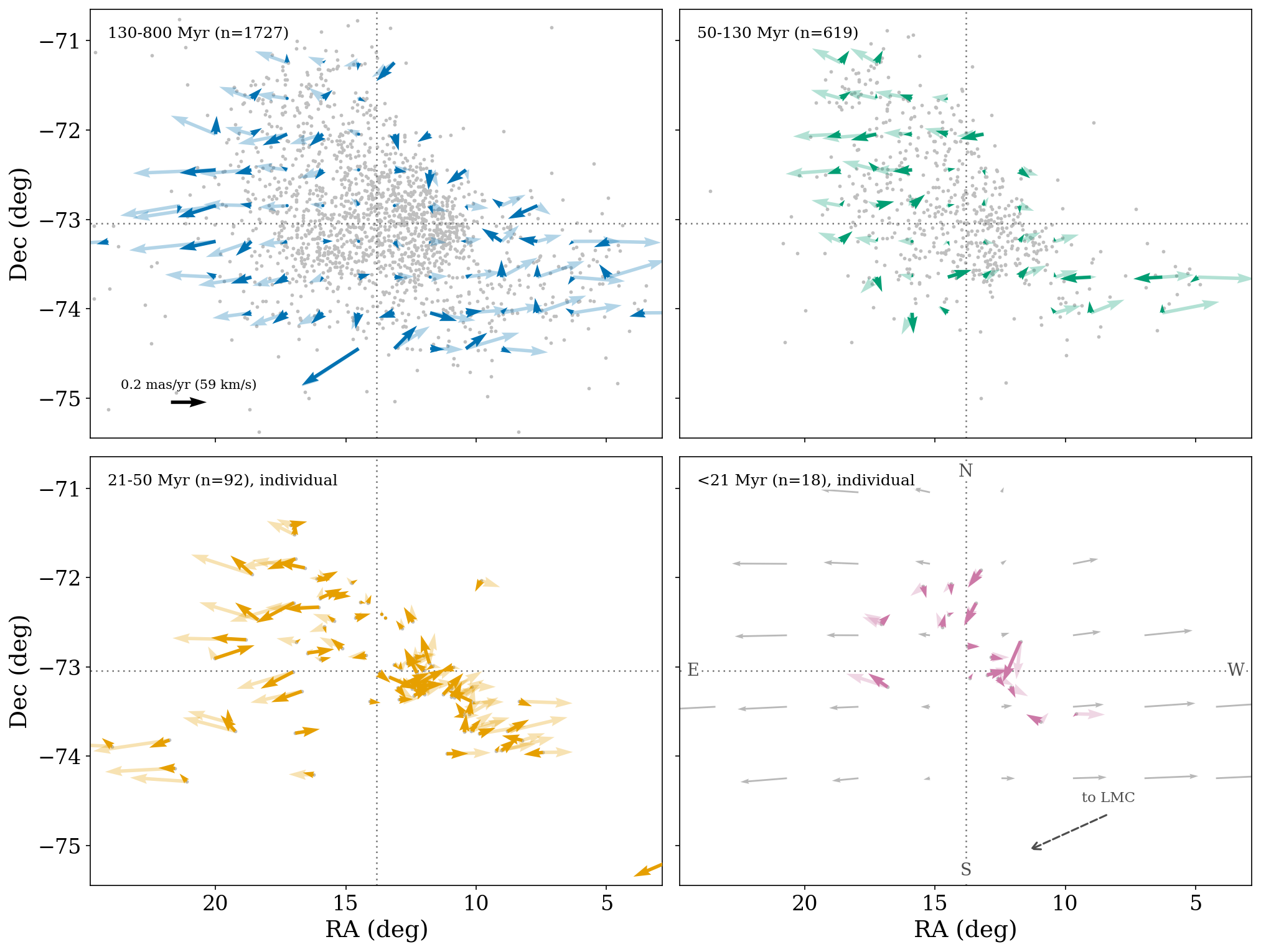}
\caption{Residual proper motions of SMC F-mode Cepheids in each age bin, after subtracting the SMC bulk motion. The scale bar corresponds to $0.2$ mas yr$^{-1}$, or $59$ km s$^{-1}$ at the distance of the SMC. Dotted lines denote the north-south (horizontal) and east-west (vertical) boundaries. For the two oldest bins (top row), colored arrows show the median residual in $0.4^\circ$ cells containing at least three Cepheids and light gray points mark all Cepheids. For the two youngest bins (bottom row), each colored arrow shows an individual Cepheid. Faded arrows show the residuals before the ordered stretching was subtracted, and solid arrows show them after. Thin gray arrows in the lower right panel show the best-fit linear model of the stretching (Equation~\ref{eq:grad}), which is fitted to all of the Cepheids at once. A dashed arrow in the bottom right panel points toward the LMC.}
\label{fig:pmresid}
\end{figure*}

For our fiducial distances, we adopt the $W_{JK}$ slope that \citet{ripepi2017} fitted to SMC fundamental-mode Cepheids above the break, $a=-3.334\pm0.021$ (their Table~3), and apply it to all periods. Figures~\ref{fig:cmd}a and b show the adopted relation and its residuals for the sample. We interpret the offset of the shorter-period Cepheids below the reported break, shown clearly in the residuals in Figure~\ref{fig:cmd}b, as a difference in distance rather than an intrinsic property of the PL relation in the SMC. We compute distances as,

\begin{equation}
d = d_0\times10^{\left[W-(a\log P+b)\right]/5},
\label{eq:dist}
\end{equation}

\noindent where $d_0=62.0$ kpc is the average SMC distance \citep{degrijs2015}. For the intercept, we set $b=\langle W-a\log P\rangle$, averaged over our sample. This differs from the zero-point shown in Figure~\ref{fig:cmd}a by a constant and changes only the mean distance and none of the trends we measure. Our distances are therefore relative, and each reflects how far a star lies in front of or behind the SMC's average.

Our own fit of the $W_{JK}$ slope above the break, $a=-3.314\pm0.026$, agrees with that of \citet{ripepi2017} within uncertainties. In addition, when we compute distances using $W_{VI}$, they agree with our near-infrared distances, with a median difference of $0.2$ kpc and a scatter of $1.8$ kpc for the $2363$ Cepheids with both estimates available.

We note that Cepheid luminosities also depend on metallicity \citep{breuval2022}. However, bright SMC Cepheids have a metallicity dispersion of only $0.08$ dex \citep{romaniello2008}, and the SMC has enriched by only $\sim0.05$ dex Gyr$^{-1}$ over the last few Gyr \citep{carrera2008,cohen2024,escala2026}, or at most $\sim0.04$ dex over the age range of our bins. We test whether either effect could produce the trends we measure in Section~\ref{sec:results}.

\subsection{Ages}
\label{sec:data-age}

A Cepheid's period also encodes its age. We convert period to age using the theoretical period-age relation of \citet{bono2005} for fundamental-mode Cepheids at SMC metallicity ($Z=0.004$, consistent with $[{\rm Fe/H}]\approx-0.75$ measured for SMC Cepheids by \citealt{romaniello2008}),

\begin{equation}
    \log({\rm age/yr}) = 8.49 - 0.79\log(P/{\rm day}).
    \label{eq:age}
\end{equation}

\noindent Our results depend on the ordering of the Cepheids in age and on how age scales with period, not on the absolute zero-point of the relation, which differs between stellar models by up to a factor of two \citep{anderson2016}. We therefore use these ages in a relative sense. We divide the sample into four period (equivalently, age) bins, which span $0.3$-$3$ d ($130$-$800$ Myr, $1727$ Cepheids), $3$-$10$ d ($50$-$130$ Myr, $619$ Cepheids), $10$-$30$ d ($21$-$50$ Myr, $92$ Cepheids), and $30$-$80$ d ($<21$ Myr, $18$ Cepheids), with median ages of $209$, $96$, $38$, and $19$ Myr. The edge at $3$ days coincides with the SMC PL break and is close to the $\sim140$ Myr boundary between young and old SMC Cepheids noted by \citet{ripepi2017}, and the remaining edges divide the younger Cepheids into bins roughly $0.5$ dex wide in period. In Figure~\ref{fig:cmd}c, we further observe that because period sets both luminosity and age, the bins separate cleanly in brightness.

We note that the period-age relation depends weakly on metallicity. At $Z=0.01$, \citet{bono2005} predict ages about $16\%$ younger than the relation at SMC metallicity at all periods, which would shift all of our ages by a common factor without changing our results. Metallicity differences among our Cepheids have an even smaller effect. To change a Cepheid's age by the factor of two or more spanned by each bin, its metallicity would need to differ from the average by more than 1 dex \citep{bono2005}, over ten times the observed spread of $0.08$ dex \citep{romaniello2008}.

\begin{figure}[t]
\centering
\includegraphics[width=\columnwidth]{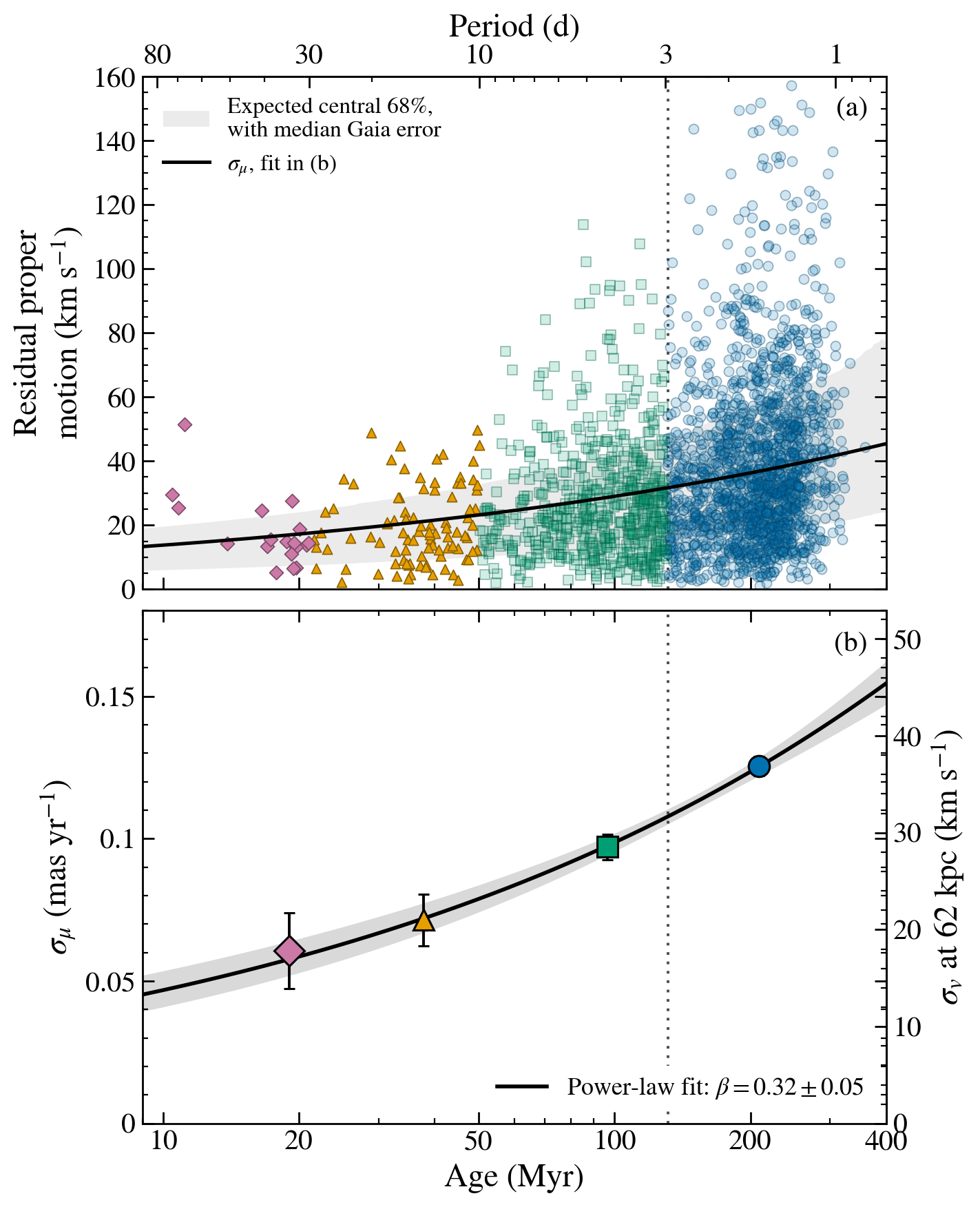}
\caption{(a) Residual proper motions of individual SMC F-mode Cepheids, after removing the SMC bulk motion and ordered stretching (Equation~\ref{eq:grad}), converted to velocity at $62$ kpc. Solid lines show $\pm\sigma_\mu$ from the fit in panel (b), and the light gray band adds the median \emph{Gaia} uncertainty in quadrature. (b) The proper-motion dispersion of SMC Cepheids in four age bins (Section~\ref{sec:data-age}), after removing ordered tidal stretching (Equation~\ref{eq:grad}) and \emph{Gaia} measurement uncertainties, with bootstrapped uncertainties. We overlay the best-fit power law ($\beta=0.32\pm0.05$; Section~\ref{sec:kinematics}). The gray band shows the $1\sigma$ uncertainty of the fit. Colors and symbols mark the age bins as in Figure~\ref{fig:cmd}. The top axis gives the corresponding pulsation period, and the right axis gives the equivalent velocity dispersion at $62$ kpc. The dotted line denotes the SMC PL break ($P=2.95$ d).}
\label{fig:avr}
\end{figure}

An interactive three-dimensional view of the Cepheids in each age bin, using the distances of Section~\ref{sec:data-pl}, is available.\footnote{\url{https://cmurray-astro.github.io/galactic_eclipse/}} 

\section{Results}
\label{sec:results}

\subsection{Older Cepheids Are Kinematically Hotter}
\label{sec:kinematics}

In the following, we investigate how the observed motions of SMC Cepheids change as a function of age.

\subsubsection{Modeling the coherent motion of the SMC}

\emph{Gaia} measures two proper-motion components for each Cepheid, one east-west ($\mu_{\alpha*}$) and one north-south ($\mu_\delta$). For each age bin, we combined these into a single proper-motion dispersion, $\sigma_\mu$, in four steps. First, we subtracted the SMC bulk motion, which we estimated using the oldest bin ($\mu_{\alpha*}=0.716$, $\mu_\delta=-1.248$ mas yr$^{-1}$). In Figure~\ref{fig:pmresid} we show the resulting residual proper motions, which display an ordered stretching of the Cepheids in the direction of the LMC in all bins. Similar coherent motions have been found in other SMC populations, and are usually interpreted as tidal stretching or expansion caused by the LMC \citep{zivick2018,niederhofer2018,niederhofer2021,gaia2021,nakano2025,vijayasree2026,rathore2026}. 

This coherent motion widens the proper-motion distribution of every age bin, so we modeled and removed it before measuring the dispersion. The tidal-driven stretching is visible in every bin (Figure~\ref{fig:pmresid}), and similar motions are seen in SMC populations of very different ages \citep{zivick2018,niederhofer2021}, so we modeled it as a single velocity field shared by all of the Cepheids. This is expected because the LMC's tide acts on all stars at a given position, and young stars inherit the motions of the gas they formed from. A single velocity field also avoids fitting the youngest bins on their own, since they contain too few Cepheids to separate ordered from random motion.

To model the observed motion, we described each Cepheid's position on the sky by its offset from the median position of our sample ($\alpha_0=13.82^\circ$, $\delta_0=-73.05^\circ$), in degrees toward the east, $x=(\alpha-\alpha_0)\cos\delta_0$, and toward the north, $y=\delta-\delta_0$. We then assumed that each proper-motion component changes linearly with position,

\begin{equation}
\mu = c_0 + c_1\,x + c_2\,y.
\label{eq:grad}
\end{equation}

\noindent We fit the three coefficients by least squares, separately for $\mu_{\alpha*}$ and $\mu_\delta$, using all of the Cepheids in our sample. We find that the eastward proper motion of the Cepheids increases by $0.14$ mas yr$^{-1}$ per degree toward the east ($38$ km s$^{-1}$ kpc$^{-1}$ at $62$ kpc), while the other three slopes are all smaller than $0.02$ mas yr$^{-1}$ deg$^{-1}$. The constant term $c_0$ absorbs any offset left after the first step, so our results do not depend on the adopted bulk motion. Fitting each age bin alone gives a similar dominant east-west gradient in every bin ($32$-$43$ km s$^{-1}$ kpc$^{-1}$), which supports our assumption of a single shared velocity field.

\subsubsection{Fitting the residual spread in proper motion with age}

After subtracting the best-fit ordered motion, we measured the spread of the remaining proper motions in each age bin separately in the east-west and north-south directions. In each direction, we measured the width of the Cepheids' proper-motion distribution as half of the range spanned by their central $68\%$. We then subtracted the median \emph{Gaia} uncertainty of the Cepheids in that direction in quadrature, which gives a corrected spread for each direction, $\sigma_{\alpha*}$ and $\sigma_\delta$. Finally, we combined the two as $\sigma_\mu=\sqrt{(\sigma_{\alpha*}^2+\sigma_\delta^2)/2}$. 

In Figure~\ref{fig:avr} we show how the residual proper motions vary with age, and the resulting $\sigma_\mu$ of each bin. Converted to velocity at $62$ kpc, $v = 4.7405\,\mu\,d$, the dispersion grows from $17.8$ km s$^{-1}$ in the youngest bin to $21.0$, $28.5$, and $36.9$ km s$^{-1}$ in successively older bins, a factor of $\sim2$.

Based on the shape of the trend in Figure~\ref{fig:avr}, we fit a power law, $\sigma_\mu\propto{\rm age}^\beta$, at the median age of each bin. We estimated the uncertainty on the dispersion of each bin by bootstrapping its Cepheids, and weighted each bin by the inverse square of this uncertainty. We find

\begin{equation}
\sigma_\mu = (6.5\pm1.6)\times\left(\frac{\rm age}{\rm Myr}\right)^{0.32\pm0.05}\ {\rm km\,s^{-1}}.
\label{eq:avr}
\end{equation}

\noindent The index, $\beta=0.32\pm0.05$, is non-zero at $6.8\sigma$. 

To test for the impact of our age bins on $\beta$, we performed several tests. First, we fit the individual Cepheid proper motions without binning. We modeled each residual proper-motion component as drawn from a Gaussian centered on zero with a width given by $\sigma_\mu$ from Equation~\ref{eq:avr} at the Cepheid's age, added in quadrature to the star's \emph{Gaia} uncertainty. Maximizing the likelihood, with uncertainties from $200$ bootstrap resamplings, we find $\beta=0.35\pm0.04$. In addition, when we apply alternative bin edges we find $\beta=0.25$-$0.32$. So, we conclude that the observed trend does not depend on our binning. 

We next apply a suite of additional robustness tests to validate $\beta$. When we re-fit without weighting, after correcting for perspective rotation \citep{vandermarel2002}, after leaving out any one bin, or after modeling the ordered motion separately for each bin or with more flexible fields (higher-order polynomials in $x$ and $y$, or the median motion of each star's nearest neighbors on the sky), we find consistent indices $\beta=0.31$-$0.37$. Without the oldest bin, we still find $\beta=0.31\pm0.10$, so the heating persists among Cepheids younger than $\sim130$ Myr. The index also depends on the slope of the period-age relation (Equation~\ref{eq:age}), and scales inversely with it. Published relations at SMC metallicity have slopes of $0.69$-$0.80$ \citep{bono2005,desomma2021}, which would give $\beta=0.32$-$0.37$. The four Cepheids brighter than $G=13$, which include the three youngest, are affected by a known rotation of the \emph{Gaia} proper-motion frame for bright stars \citep{cantatgaudin2021}. If we correct for this effect for those sources, the dispersion of the youngest bin moves from $18$ to $15$ km s$^{-1}$ and gives $\beta=0.35\pm0.04$, so our uncorrected value is conservative. We note that the dispersion also grows with age in both directions on the sky, from $19$ and $17$ km s$^{-1}$ east-west and north-south respectively in the youngest bin to $42$ and $30$ km s$^{-1}$ in the oldest bin.

Finally, we consider the impact of distance on each Cepheid's proper motion. Stars that share the same space velocity appear to move more slowly when they are farther away \citep{niederhofer2021,nakano2025}, so the line-of-sight depth of each bin can add to its proper-motion dispersion. For a Cepheid at PL distance $d$, the SMC bulk motion $\mu_{\rm sys}$ appears scaled by $d_0/d$, where $d_0=62$ kpc. To test this effect, we subtracted $\mu_{\rm sys}(d_0/d-1)$ from each proper motion, and then refitted the ordered motion (Equation~\ref{eq:grad}). We find that the correction is about $6$ km s$^{-1}$ per kpc north-south and $3$ km s$^{-1}$ per kpc east-west. The distance uncertainty \citep[$1.35\rm\,kpc$;][]{ripepi2017} adds an error to each corrected proper motion, and is independent of the \emph{Gaia} error, so we subtracted both in quadrature. Following this correction, we find that the dispersions in each bin are $32.8\pm1.0$, $24.2\pm1.0$, $21.0\pm2.1$ and $29.5\pm8.8$ km s$^{-1}$ from the oldest bin to the youngest, and the overall fitted index is $\beta=0.31\pm0.08$. Although the corrected dispersion of the youngest bin is similar to that of the oldest, its uncertainty is large because of its small sample size, and it therefore has little weight in the fit. If we instead perform an unweighted fit for $\beta$ and give the youngest bin the same influence as the others despite its uncertainty being up to nine times larger, we find $\beta = 0.06 \pm 0.13$. In addition, six of the youngest sources are saturated in VMC (Section~\ref{sec:extent}), so their distances and corrections are less reliable. When we exclude the six saturated Cepheids, the dispersion of the youngest bin falls to $11.8\pm5.1$ km s$^{-1}$ and a weighted fit gives $\beta=0.34\pm0.06$. As an final test, we converted each proper motion to velocity at the star's own distance, rather than at $62$ kpc, and subtracted the distance and \emph{Gaia} uncertainties in quadrature, and find $\beta=0.37\pm0.10$.

\begin{figure}[t]
\centering
\includegraphics[width=\columnwidth]{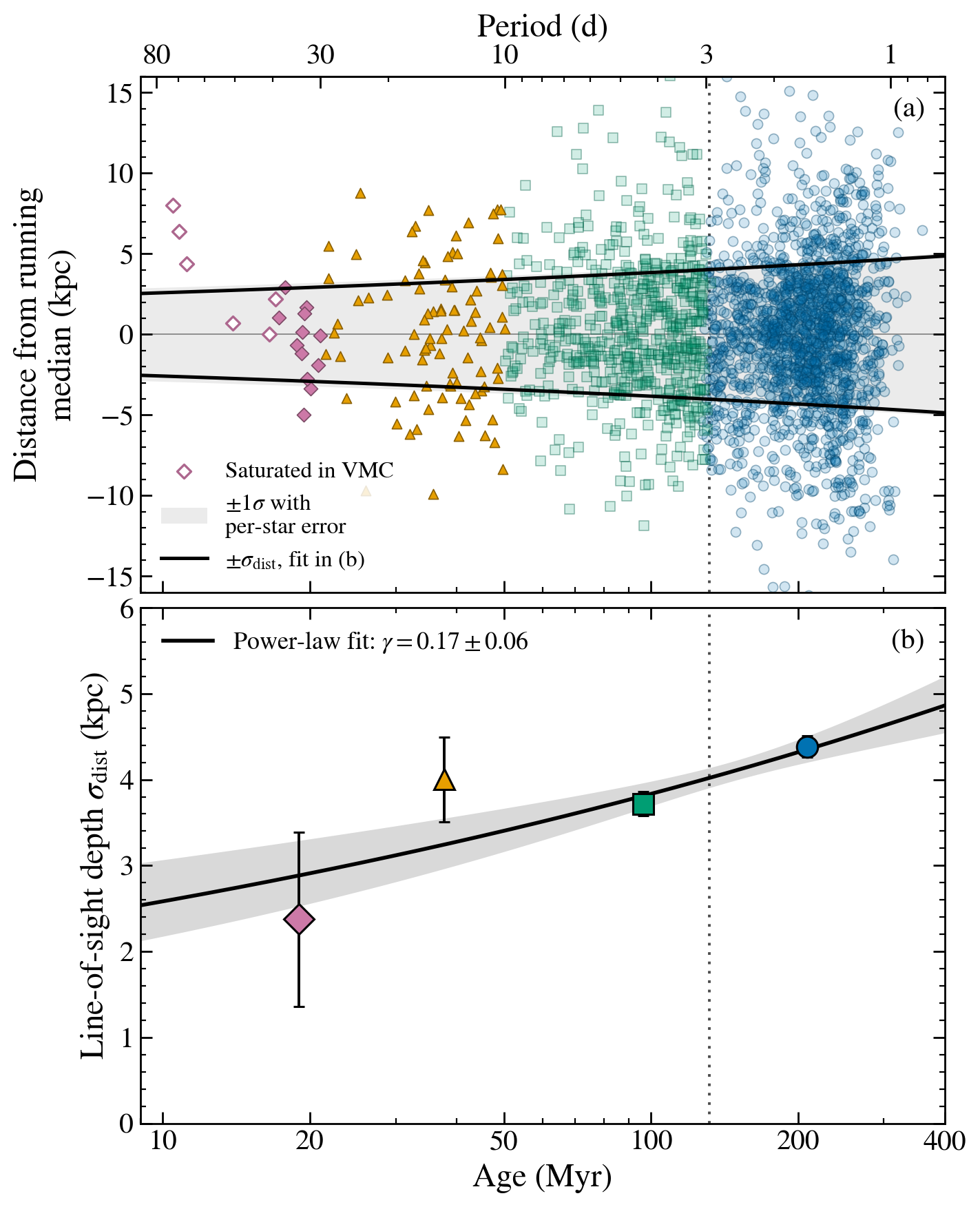}
\caption{(a) Distance of each Cepheid from the running median of distance with age (Figure~\ref{fig:distage}a). Solid lines show $\pm\sigma_{\rm dist}$ from the fit in panel (b), and the light gray band adds the per-star distance uncertainty in quadrature. Open diamonds mark the six Cepheids that are saturated in VMC (Section~\ref{sec:extent}). (b) 
Line-of-sight depth of SMC F-mode Cepheids as a function of age, measured as half of the range spanned by the central $68\%$ of distances in each age bin after subtracting the per-star distance uncertainty in quadrature (Section~\ref{sec:extent}). The line shows the best-fit power law, $\gamma=0.17\pm0.06$, and the gray band its $1\sigma$ uncertainty. The dotted line denotes the SMC PL break ($P<2.95$ d). Colors and symbols mark the age bins as in Figure~\ref{fig:cmd}, and the top axis gives the corresponding pulsation period.}
\label{fig:depthage}
\end{figure}

\subsection{Older Cepheids Are More Spread Out Along the Line-of-Sight}
\label{sec:extent}

Next, we investigate how the line-of-sight distribution of Cepheids evolves as a function of age. We estimated the line-of-sight depth, $\sigma_{\rm dist}$, of each age bin from the spread of its distances, $\sigma_{\rm obs}$, measured as half of the range spanned by the central $68\%$ of distances. As for the proper motions (Section~\ref{sec:kinematics}), this de-emphasizes the outermost stars (seen clearly in the interactive 3D figure), which include likely blends (see below). We subtracted the per-star distance uncertainty, $\sigma_{\rm err}=1.35$ kpc \citep[appropriate for $W_{JK}$;][]{ripepi2017}, in quadrature, to compute $\sigma_{\rm dist}$,

\begin{equation}
\sigma_{\rm dist} = \sqrt{\sigma_{\rm obs}^2 - \sigma_{\rm err}^2}.
\end{equation}

\noindent In Figure~\ref{fig:depthage} we show the individual Cepheid distances relative to their median, as well as how $\sigma_{\rm dist}$ varies with the median age of each bin. We fit a power law, $\sigma_{\rm dist}\propto{\rm age}^\gamma$, weighted as in Section~\ref{sec:kinematics}, and find

\begin{equation}
\sigma_{\rm dist} = (1.74\pm0.55)\times\left(\frac{\rm age}{\rm Myr}\right)^{0.171\pm0.063}\ {\rm kpc}.
\end{equation}

\noindent The depth grows from $2.4$ kpc in the youngest bin to $4.4$ kpc in the oldest. The index, $\gamma=0.17\pm0.06$, is non-zero at $2.7\sigma$. When we recomputed the fit with our own near-infrared PL slope, the index is $0.18\pm0.06$. Alternative bin edges give $\gamma=0.17$-$0.18$, so the trend does not depend on our fiducial choice of bins. If we adopted a period-age slope within the range given in Section~\ref{sec:kinematics}, we find $\gamma=0.17$-$0.20$.

The analysis above assumes that the per-star uncertainty, $\sigma_{\rm err}$, is the same in every bin, and does not consider differences between bins. These are most likely for the oldest Cepheids, since nearly all of them lie below the PL break, where the scatter of the PL relation may be larger. We estimate that our observed trend would disappear if $\sigma_{\rm err}$ were twice as large for the oldest Cepheids, $2.7$ kpc, as for the younger ones. The near-infrared and optical distances of each Cepheid measure the same true distance, so the spread of their difference tracks the errors that differ between the two. We find that this spread is at most $30\%$ larger in the oldest bin than in the younger bins. Any errors shared between the two, such as a Cepheid's position within the instability strip, could still be larger below the break, and our sample cannot test them.

We also fit the individual distances without binning them by age. We modeled each distance as being drawn from a Gaussian whose width is the power-law depth at the Cepheid's age, added in quadrature to $\sigma_{\rm err}$. We allowed the center of this Gaussian to differ between Cepheids older and younger than $130$ Myr (Section~\ref{sec:offset}). Following \citet{hogg2010}, we added a second, broad Gaussian with a free width and weight to absorb outliers such as blends. We maximized the likelihood and estimated the uncertainties from $100$ bootstrap resamplings. The fit places $9\%$ of the Cepheids in the broad component ($13$ kpc wide), and results in $\gamma=0.17\pm0.04$. We conclude that the trend does not depend on how we treat the outermost Cepheids.

In addition, we tested how the trend depends on our assumption that a single PL relation applies to all Cepheids. Our fiducial distances extrapolate the slope measured above the break, $-3.334$ \citep{ripepi2017}, to the $1705$ Cepheids below it. We instead assigned the Cepheids on each side of the break their own PL relation, and recomputed the distances. First, we kept the slope at $-3.334$ on both sides and fit a separate zero-point to each side of the break. The zero-point, defined at $\log P=0$, is $16.37\rm \, mag$ above the break and $16.46\rm\,mag$ below it, and with this distinction the index falls to $\gamma=0.12\pm0.05$. Second, we also fit the slope below the break. We find a slope of $-3.61\pm0.05$ and a zero-point of $16.50\pm0.01\rm\,mag$, and with these distances the index falls to $\gamma=0.10\pm0.05$. Repeating the unbinned fit described above with this set of distances gives $\gamma=0.12\pm0.04$. Overall, the trend remains positive but weakens in significance. 

Alternatively, if we instead measured the depth as the standard deviation of the distances, which includes the outermost stars, we find a steeper trend ($\gamma=0.24\pm0.04$, $5.7\sigma$), mainly because of $\sim30$ old Cepheids with PL distances below $45$ kpc that are likely blends \citep{jacyszyn2016,ripepi2017}. A stricter RUWE cut ($\leq1.2$) gives $\gamma=0.15\pm0.06$, and optical distances, which respond differently to dust and blending, give $\gamma=0.12$-$0.15$. 

Finally, six Cepheids are brighter than the $K_s\approx11.5$ mag saturation limit of VMC \citep{ripepi2012}. They include the three youngest ($P=66$-$74$ d), which appear $\sim5$ kpc too distant. When we exclude all six, the trend steepens ($\gamma=0.19\pm0.08$), so including them is conservative.

\subsection{Older Cepheids Lie Farther Away}
\label{sec:offset}

\begin{figure}[t]
\centering
\includegraphics[width=\columnwidth]{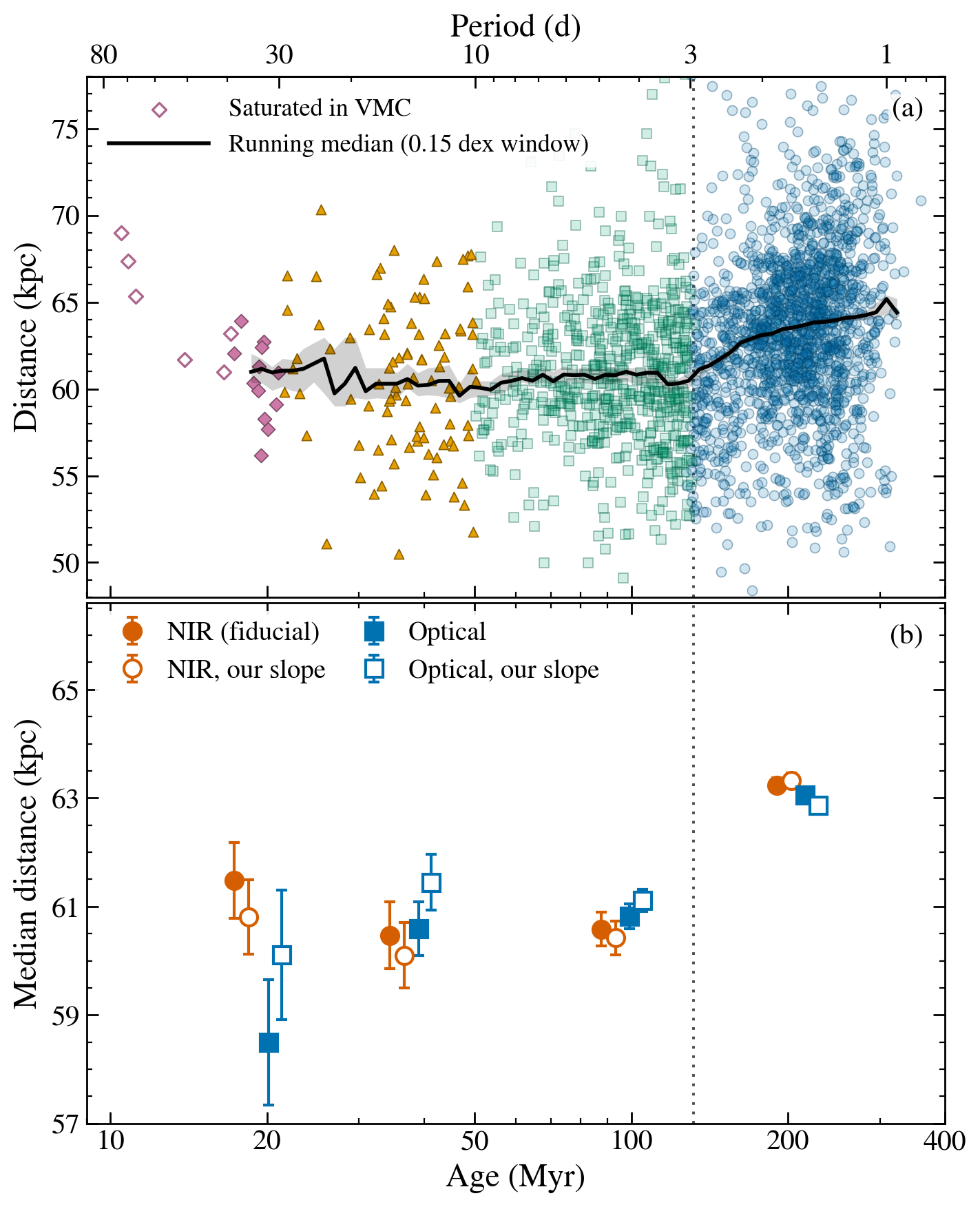}
\caption{(a) Near-infrared distances of individual SMC F-mode Cepheids. The line shows their running median over $0.15$ dex in age, with its bootstrapped $1\sigma$ band. Open diamonds mark the six Cepheids that are saturated in VMC (Section~\ref{sec:extent}). (b) 
Median distance of SMC F-mode Cepheids in four age bins (Section~\ref{sec:data-age}), in the near-infrared (red) and optical (blue), using published (filled) and our own (open) fitted PL slopes. The error bars are bootstrap uncertainties on the medians. The dotted line denotes the SMC PL break ($P<2.95$ d).}
\label{fig:distage}
\end{figure}

We also explore the relationship between Cepheid distance and age. In Figure~\ref{fig:distage}, we show these distances along with the median distance in each age bin under a range of assumed PL slopes. For our fiducial PL slope, we find that the median distance of the oldest age bin ($130$-$800$ Myr) is $2.53\pm0.32$ kpc ($7.9\sigma$) larger than that of all younger Cepheids combined, with uncertainties computed by bootstrapping the sample with replacement. This offset, $\Delta$, appears in every PL calibration we tried, including our own near-infrared and optical fits and the LMC relation, with $\Delta\approx1.8$-$2.9$ kpc and a significance of $\gtrsim8\sigma$ in each. Its size depends on the PL slope because old and young Cepheids differ greatly in period, and a change of $0.02$ in slope moves $\Delta$ by $\sim0.35$ kpc.

As Figure~\ref{fig:distage} shows, in both individual stars and bins, Cepheids younger than $\sim130$ Myr lie at roughly the same distance and the offset arises between the oldest bin and the rest. This is also the age of the SMC PL break \citep[$P=2.95$ d;][]{ripepi2016}, so the distance to every Cepheid in the oldest bin relies on our assumption that the PL relation continues linearly below the break (Section~\ref{sec:data-pl}). This fails only if the more metal-poor SMC has a near-infrared break that the LMC lacks, which the SMC Cepheids cannot test by themselves, because a separate zero-point below the break \citep[e.g.,][]{ripepi2017} would absorb any real difference in distance across it. \citet{deb2019} fitted SMC Cepheid PL relations both with and without a break at $\log P=0.4$ and found that the overall geometry of the SMC did not change significantly between the two. Their broken relations have a separate zero-point below the break, however, so they cannot test our offset. 

Overall, the significance of $\Delta$ is statistical. When we kept the slope at $-3.334$ and fit a separate zero-point on each side of the break (as in Section~\ref{sec:extent}), the offset vanishes ($\Delta=-0.15\pm0.33$ kpc). This is by construction, because the separate zero-points place the Cepheids on both sides of the break at the same median distance. When we instead fit both the slope and the zero-point below the break (Section~\ref{sec:extent}), the offset falls to $\Delta=0.7\pm0.3$ kpc.

We find that the offset is consistent when we compute it within individual quadrants of the SMC ($\Delta\approx1.8$-$2.6$ kpc) and with a stricter RUWE cut ($2.42\pm0.31$ kpc). It is not caused by reddening, which is indistinguishable across the age bins. It is also unlikely to be caused by metallicity. To produce the full offset, the older Cepheids would need to be $\sim0.3$ dex more metal-poor than the younger ones, a factor of $\gtrsim 3$ more than both the SMC's enrichment over this period and the observed spread in metallicity of its Cepheids (Section~\ref{sec:data-pl}). On our distance scale, the younger Cepheids lie at a median distance of $60.7$ kpc, close to the nearer of the two superimposed structures identified by \citet{murray2024}. We discuss this connection further in Section~\ref{sec:m24}.

\section{Discussion}
\label{sec:discussion}

Taken together, our results show that older SMC Cepheids are kinematically hotter, more extended and more distant than younger ones. The kinematic trend relies only on \emph{Gaia} proper motions, while the depth and the offset rely on PL distances, yet they point to a consistent picture in which the SMC's young stellar population has been progressively disturbed over the last few hundred Myr.

\subsection{A rapid rise in velocity dispersion with age}
\label{sec:heating}

The index we measure for the age-velocity relation in the SMC, $\beta=0.32\pm0.05$, is similar to that of the Milky Way disk, where secular heating by spiral arms and molecular clouds gives $\beta\approx0.34$-$0.40$ \citep{nordstrom2004,aumer2009,holmberg2009}. However, Milky Way disk stars take $\sim10$ Gyr to reach velocity dispersions similar to those of our oldest Cepheids, whereas the SMC's Cepheids reach them within $\sim200$ Myr. Secular processes are unlikely to heat stars this quickly, particularly in a low-mass galaxy without strong spiral structure. Instead, the rapid rise we measure points to the SMC's tidal interaction with the LMC. However, this age sequence traces the heating of each population only if they all formed with similar kinematics. The older Cepheids may also have formed from more turbulent gas \citep[e.g.,][]{leaman2017}, and our data cannot separate these two effects.

Older populations in the SMC suggest that this rapid heating does not continue to older ages. SMC red giants, which are several Gyr old, have line-of-sight velocity dispersions of $\sim26$-$27$ km s$^{-1}$ \citep{harris2006,dobbie2014a}, lower than those of our oldest Cepheids ($30$ and $42$ km s$^{-1}$ north-south and east-west, or $29$ and $36$ km s$^{-1}$ after the distance correction of Section~\ref{sec:kinematics}), although there is a dynamical gradient between the younger and older giants \citep{dobbie2014a}, consistent with slow heating over Gyr. This comparison uses line-of-sight dispersions for the red giants and transverse dispersions for the Cepheids. It may therefore be affected by velocity anisotropy, and by the different regions of the SMC each sample covers. However, if we extrapolate our power law to these ages, we predict dispersions of $\sim90$ km s$^{-1}$, which is far above those measured. The steep rise we measure may therefore be confined to stars formed during the SMC's recent interaction with the LMC, with slower, secular-like heating setting the kinematics of older populations.

\subsection{Comparison with complementary studies of SMC structure and kinematics}
\label{sec:relatedwork}

Using the same Cepheid catalogs, \citet{jacyszyn2016} showed qualitatively that younger Cepheids lie closer than older ones, which our distance offset confirms with near-infrared distances. Kinematically, the apparent rotation of SMC stellar populations changes with age \citep{dhanush2025}, SMC Cepheids show an ordered expansion in their proper motions \citep{nakano2025}, and even the oldest tracers show a tidal expansion signature \citep{vijayasree2026}. Like our results, these studies point to an SMC whose younger populations are kinematically distinct from its older ones.

Using $N$-body hydrodynamical simulations, \citet{rathore2026} recently showed that a close SMC-LMC passage $\sim100$ Myr ago can reproduce the SMC's observed disequilibrium between its gas and stellar kinematics, which offers a plausible origin for the heating we measure. The ordered stretching of the Cepheids in the direction of the LMC (Figure~\ref{fig:pmresid}) is also qualitatively consistent with the outward motions they predict. Their models also place the main body of the SMC on the near side, with more distant and extended tidal debris behind it. Our results follow this picture if the oldest Cepheids have been progressively drawn out into this debris. 

The chemistry of the SMC tells a similar story. In the eastern SMC, red giants on the near side are more metal-rich than those on the far side, which resemble the metal-poor outskirts of the galaxy \citep{almeida2024}. A chemically distinct population also preferentially traces the foreground \citep{escala2026}, and the young stars and gas form two structures of different composition \citep{murray2024}. The near and far sides of the SMC therefore appear to differ in both chemistry and age.

If the LMC interaction shaped the SMC's line-of-sight 
structure, the Cepheid population should also record when it happened. Studies of the SMC-LMC interaction history date their most recent collision to have occurred $\sim100$-$250$ Myr ago \citep{besla2012,diazbekki2012,zivick2018,choi2022,rathore2026}. Our distance offset appears at a similar age, $\sim130$ Myr, which also separates the two peaks in the age distribution of SMC Cepheids \citep{subramanian2015,jacyszyn2016,ripepi2017}. Because this coincides with the SMC PL break and depends on the absolute calibration of the period-age relation, we read it as a suggestive rather than robust timing of the interaction. The kinematic heating, by contrast, rises continuously with age and does not single out a particular epoch. However, it is unlikely to continue to much older stars (Section~\ref{sec:heating}).

\subsection{Connection to the two-component structure of Murray et al. (2024)}
\label{sec:m24}

\citet{murray2024} identified two superimposed star-forming systems in the young stars and gas of the SMC, separated by $\sim5$ kpc along the line-of-sight ($d_1\approx61$ and $d_2\approx66$ kpc). Using deeper VMC photometry of the central $1.8$ deg$^2$ of the SMC, \citet{ripepi2026} recently found a similar split among Cepheids younger than $116$ Myr, at $61.3$ and $65.0$ kpc. The depth of the $110$ Cepheids younger than $50$ Myr ($\sigma_{\rm dist}\approx3.9$ kpc) in our sample is too large for a free two-component fit to resolve the same structures. We therefore performed a fit by fixing two components at $d_1$ and $d_2$, fitting only their shared width and relative weights. For these Cepheids, the best fit places all of the weight on the nearer structure, and at least $92\%$ of them belong to it (95\% confidence). The fit therefore reduces to a single broad component at $d_1$. On our distance scale, the young Cepheids therefore trace the nearer structure. This comparison depends on the absolute zero-points of both distance scales, however, and increasing $d_0$ by $1$ kpc lowers this limit to $71\%$. Radial velocities from \emph{Gaia} DR4 should sharpen this test without relying on the distance zero-point.

\section{Summary}
\label{sec:summary}

Using $2456$ fundamental-mode SMC Cepheids with VMC near-infrared photometry and \emph{Gaia} DR3 proper motions, we find that older SMC Cepheids are kinematically hotter. Their proper-motion dispersion scales with age to the power of ${0.32\pm0.05}$. Their line-of-sight depth also grows with age, to the power of ${0.17\pm0.06}$. In addition, Cepheids older than $\sim130$ Myr lie $2.53\pm0.32$ kpc farther than younger ones, although this offset arises across the SMC PL break. These results, from a single homogeneous and age-tagged tracer, add independent evidence that the SMC's stellar populations are being actively reshaped by their interaction with the LMC, rather than settled into dynamical equilibrium. \emph{Gaia} DR4 will improve these proper motions and add radial velocities for more of the young Cepheids. This will allow a direct test of the trends we measure here.

\begin{acknowledgments}

This work made use of Claude (Anthropic) Opus 5.5 to assist with the development and debugging of the software pipeline used to construct and analyze the catalog, and with the revision of this manuscript for grammar and clarity. The authors reviewed, verified, and take full responsibility for all code, analyses, and text presented in this work.

\end{acknowledgments}

\software{astropy \citep{astropy2013,astropy2018,astropy2022}, astroquery \citep{astroquery2019}, numpy \citep{numpy2020}, scipy \citep{scipy2020}, matplotlib \citep{matplotlib2007}}

\facilities{Gaia, OGLE, VISTA}

\bibliography{ms}{}
\bibliographystyle{aasjournalv7}

\end{document}